\documentclass[aps,final,notitlepage,oneside,twocolumn,nobibnotes,nofootinbib,
superscriptaddress,noshowpacs,centertags]{revtex4-1}

\usepackage[utf8]{inputenc}
\usepackage[english]{babel}
\usepackage{graphicx}
\usepackage{latexsym}
\usepackage{amssymb}
\usepackage{amsmath}
\usepackage{float}
\usepackage{color}

\begin{document}

 JETP 2026, v 170, pp 417-418

 \vskip 10mm

\title{Black Hole Radiation and Particle Creation in a Gravitational Field}

\author{V. N. Lukash}\thanks{e-mail: lukash@asc.rssi.ru}
\affiliation{Astro Space Center, P. N. Lebedev Physical Institute, Russian Academy of Sciences, Moscow, 117997 Russia}
\author{E. V. Mikheeva}\thanks{e-mail: helen@asc.rssi.ru}
\affiliation{Astro Space Center, P. N. Lebedev Physical Institute, Russian Academy of Sciences, Moscow, 117997 Russia}

\maketitle
 
 \vskip 10mm
 
 In the 1970s, in the USSR research groups led by prominent scientists were working in astrophysics and gravitation, and their publications and talks were followed with particular attention. Among them was the group of Ya.B. Zel’dovich, made up of very young scientists, many of whom were not yet 30 years old. 
 
 The leading expert on the theory of gravitation in this group was I.D. Novikov. At that time, he and Ya.B. Zel’dovich were writing the book ``The Structure and Evolution of the Universe'', which for a decade served as the textbook and reference book on cosmology. There was no internet in those days, and the best way to learn about scientific news was at a conference or a seminar. Stephen Hawking also came to Moscow to take part in such a conference. Among the talks he attended was one by Ya.~B.~Zel’dovich, who argued that a black hole can radiate energy, but only if it rotates. It is interesting to note that the idea that the black hole metric is nonstationary beneath the event horizon already existed at that time \cite{3}---the concepts of T- and R-regions had already been formulated. But, apparently the understanding that a nonstationary gravitational field inevitably leads to particle production had not yet taken shape as a general concept, that somewhat later developed into a description of the mechanism for generating cosmological gravitational waves and density perturbations. 
 
 The intrinsic radiation of black holes---of both massless and massive particles---has taken a special place in modern physics. It has a serious theoretical foundation but has not yet been detected experimentally, and without such a detection, some shadow of doubt will inevitably continue to prompt attempts to revise the conclusions about the possibility of such radiation.

Ya.~B.~Zel’dovich and J.~Bekenstein came closest to discovering black hole radiation, but it was S.~Hawking who discovered it. Ya.~B.~Zel’dovich, who had been working on particle production since the turn of the 1960s and 1970s \cite{4}, knew that particles can not be created from the vacuum in a static gravitational field (and often referred to this as a theorem), but he believed that particles can not be created in a black hole either, since the
gravitational field far from a black hole is indeed static, as it is for a planet. J.~Bekenstein looked at the situation from a different point of view and proved that a black hole has nonzero entropy proportional to the area of its event horizon \cite{5}, but he did not derive the coefficient of this proportionality (he knew general relativity but did not go as far as quantum mechanics).

At a seminar at the Sternberg Astronomical Institute (SAI), Ya.~B.~Zel’dovich called Hawking’s 1974 paper erroneous. There were people in the audience who knew that inside the event horizon the black hole metric depends on time, but they kept silent (apparently, Zel’dovich’s authority worked in science as well). R. Penrose, however, who was also in the audience and whom Zel’dovich addressed directly, replied: ``I have read Hawking’s paper,
and it is correct.'' At the next SAI seminar (a week later), Ya.~B.~Zel’dovich ``put on sackcloth and ashes'' and acknowledged that Hawking was right. This is normal in science (it does happen), and it leads to correct answers---which is what science rests upon. 

The effect of particle creation in a nonstationary gravitational field has remained a common thread running through cosmology. Initially, the anisotropy of the gravitational field was regarded as the cause of particle creation \cite{1}. In the 1970s, this way of research was considered the main one in general relativity, and the discovery of Hawking radiation strengthened its position, since the interior of a black hole is described by a spatially anisotropic homogeneous cosmological model. Yet the principal cause of particle creation from the vacuum in a nonstationary gravitational field has not gone away: it is precisely the time dependence of the Friedmann model that gave rise to the cosmological density perturbations in the early Universe, from which galaxies and all of observational cosmology evolved \cite{6}.

Particle creation from the vacuum is inevitably associated with vacuum polarization\footnote{The two can be separated only when the coupling constant is small. In the present case, such a constant exists: $10^{-5}$, the small amplitude of primordial density perturbations.}. They share a single cause: the vacuum in an external force field. In the present case, the external field is the gravity of the vacuum itself, and the response of the vacuum to the external force produces both polarization (nonzero vacuum density and entropy) and particle creation (scalar and tensor metric fluctuations giving rise to cosmological density
perturbations and gravitational waves). Today, this effect underlies the cascade relaxation of the vacuum as a generator of the whole of observational cosmology \cite{7}. During the evolutionary epochs when the vacuum dominates the total matter density, the scale factor grows with acceleration in time, and the region of space undergoing inflation grows, approaching Friedmann symmetry. Paradoxically, cosmological inflation itself is not a panacea for solving many problems of cosmology, but merely a consequence of the slow relaxation of the physical vacuum (the ground state of all fields, $\vert\epsilon+p\vert\ll \epsilon$).



\begin{thebibliography}{99}

\bibitem{3} I. D. Novikov, \textit{Note on the Space-Time Metric Inside the Schwarzschild Singular Sphere}, Sov. Astron. \textbf{5}, 423 (1961).
\bibitem{4} Ya. B. Zel’dovich, \textit{Particle Production in Cosmology}, JETP Lett. \textbf{12}, 307 (1970).
\bibitem{5} J. D. Bekenstein, \textit{Black Holes and Entropy}, Phys. Rev. D \textbf{7}, 2333 (1973).
\bibitem{1} Ya. B.  Zel’dovich and A. A. Starobinsky, \textit{Particle Production and Vacuum Polarization in an Anisotropic Gravitational Field}, Sov. Phys. JETP \textbf{34}, 1159 (1972).
\bibitem{6} V. N. Lukash, \textit{Production of Sound Waves in the Early Universe}, JETP Lett. \textbf{31}, 596 (1980); \textit{Production of Phonons in an Isotropic Universe}, Sov. Phys. JETP \textbf{52}, 807 (1980).
\bibitem{7} V. N. Lukash and E. V. Mikheeva, \textit{Cascade Relaxation of the Gravitating Vacuum as a Generator of the Evolving Universe}, JETP Lett. \textbf{121}, 399 (2025).

\end{thebibliography}
\end{document}